\documentclass[%
reprint,superscriptaddress,amsmath,amssymb, floatfix,aps,prl,twocolumn]{revtex4-2}
\usepackage{amsmath,amssymb,color,bm,graphicx}
\usepackage[colorlinks=true,linkcolor=blue,citecolor=blue,urlcolor=red]{hyperref}

\usepackage{orcidlink}
\usepackage[normalem]{ulem}  

\begin{document}

\title{Revisiting the maximum size of neutron star mountains}

\author{Rajesh Maiti~\orcidlink{0009-0008-5947-3060}}
\affiliation{Inter-University Centre for Astronomy and Astrophysics, Ganeshkhind, Pune 411007, India}

\author{Nikolai Shchechilin~\orcidlink{0000-0001-5827-8097}}
\affiliation{Department of Physics, School of Science, Institute of Science Tokyo, Tokyo  152-8550, Japan}
\affiliation{Institut d’Astronomie et d’Astrophysique, Universite Libre de Bruxelles - CP226, 1050 Brussels, Belgium}

\author{Nicolas Chamel~\orcidlink{0000-0003-3222-0115}}
\affiliation{Institut d’Astronomie et d’Astrophysique, Universite Libre de Bruxelles - CP226, 1050 Brussels, Belgium}

\author{Debarati Chatterjee~\orcidlink{0000-0002-0995-2329}}
\affiliation{Inter-University Centre for Astronomy and Astrophysics, Ganeshkhind, Pune 411007, India}


\begin{abstract}
The maximum non-axisymmetric deformation in neutron stars or the size of so-called ``mountains", 
is among the crucial questions that determine the detectability of the resulting continuous gravitational wave emission.
Previous studies derived important estimates for the maximum sustainable quadrupolar deformation within Newtonian and general relativistic frameworks, 
while more recent works rectified the boundary conditions at the fluid-elastic interfaces. Here, we revise the formation of mountains within a general relativistic framework using realistic crustal composition and equation of state, while ignoring the possible appearance of a nuclear-pasta mantle. Specifically, we introduce a novel approach that follows the progressive growth of yielded regions and consistently accounts for the evolving liquid-solid boundaries. This method enables us to determine the maximum sustainable deformation beyond the initial crustal fracture.
The resulting ellipticities exceed previous estimates by more than two orders of magnitude, and can therefore modify the expected gravitational wave signal, improving the prospects for detection with next-generation instruments. We also demonstrate how future measurements could reveal valuable insights into the mechanisms responsible for mountain formation in neutron stars. 

\end{abstract}
\maketitle

\section{Introduction}
\label{sec:intro}


Neutron stars (NS) are among the primary sources of gravitational waves (GW). These compact stars are unique astrophysical laboratories
given their extreme properties that are well beyond the currently accessible realms of terrestrial experiments~\cite{Baym_2017REV,Blaschke&Chamel2018,Vidana_2020REV, Lattimer_2021REV}. While multi-wavelength electromagnetic observations provide a wealth of insights, the recent direct detection of GW from the binary NS merger event GW170817 opened a novel window to probe their elusive interior. Isolated NSs can also be important sources of continuous GW~\cite{Riles_2023REV, Wette_2023REV, Gittins_2024Rev, Jones&Riles_2025REV}, resulting from non-axisymmetric deformations such as due to 
``mountains". 
Non-detection of continuous waves (CW) with the current sensitivities of GW detectors has led to important upper limits on the deformation or ``ellipticity" of known pulsars~\cite{Abbott_LVK2022_O2_O3,Abac_LVK2025_O4a, Abac_LVK2026_O4ab_narrowband}. This calls for systematic 
revision of the theoretical models describing mountain formation. \\

Over the past two decades, extensive efforts have been devoted to understanding NS mountains, including crust-supported~\cite{Ushomirsky_MNRAS_2000,Haskell_MNRAS_2006,McDaniel_Ownen_PRD_2013,Gittins_MNRAS_2020,Gittins_MNRAS_2021, Morales_2022MNRAS,Gangwar&Jones2024,Jones&Hutchins_2025} and magnetic~\cite{Colaiuda_2008,Glampedakis_2012,Soldateschi_2021,Brusco_2026} mountains. Here, we focus on the former 
as magnetars are not expected to be promising CW sources for the current LIGO-Virgo-Kagra (LVK) detector sensitivity~\cite{Pagliaro_2023,Pagliaro_2025}. Previous studies estimated the maximum sustainable quadrupolar deformation within Newtonian and general relativistic frameworks using both simplified and realistic equations of state (EoS)~\cite{Ushomirsky_MNRAS_2000,Haskell_MNRAS_2006,McDaniel_Ownen_PRD_2013}. Although these works established important upper limits, they suffered from inconsistencies in satisfying the boundary conditions at fluid-elastic interfaces. More recently, Gittins et al.~\cite{Gittins_MNRAS_2020} have introduced a force-based formalism that consistently satisfies the boundary conditions and extended it to fully relativistic stars with realistic EoS~\cite{Gittins_MNRAS_2021}. Morales and Horowitz~\cite{Morales_2022MNRAS} revisited the mountain calculation 
using the Newtonian formalism of Gittins et al.~\cite{Gittins_MNRAS_2020}, but adopted a different deforming force acting predominantly in the transverse direction. They obtained a maximum ellipticity of $7.4\times 10^{-6}$, which is larger than that reported in Ref~\cite{Gittins_MNRAS_2020}. These studies demonstrated that the maximum sustainable quadrupole deformation depends sensitively on the deforming force, providing the current state-of-the-art framework for modelling crust-supported mountains. However, the calculation was terminated when a certain region in the crust first reaches the breaking strain, which, for the cases considered, occurs at the top of the outer crust. This criterion does not account for the remaining regions of the crust that are still capable of supporting additional elastic deformation.\\

Motivated by this limitation, in this paper we revisit the maximum sustainable quadrupole 
deformation of NS by introducing a self-consistent treatment of crustal yielding. Instead of terminating the calculation at the onset of crustal failure, we follow the evolution of the elastic crust as yielded regions progressively develop and relax while the remaining crust continues to support the deformation.
We also assess the implications of our new approach for CW emission.

\section{Formalism}
\label{sec:formalism}

Crustal mountains may arise through various mechanisms. One possible scenario is that a NS solidifies in the presence of a deforming force, such that after the force is removed, the elastic crust retains a residual deformation. The deviation from sphericity is characterized by the mass multipole moments,
\begin{equation}
\label{eq:Qlm_gen}
    Q_{\ell m} = \int \delta \rho(r, \theta, \phi)\; r^\ell \;Y^*_{\ell m} \;dV,
\end{equation}
where $\delta \rho (r, \theta, \phi)$ is the perturbation in mass-density and $Y_{\ell m}^*$ is the complex conjugate of the spherical harmonics of order ($\ell,m$). The dominant contribution to GW emission arises from the quadrupole moment $Q_{22}$. The corresponding ellipticity ($\epsilon$) is given by~\cite{Owen2005},
\begin{equation}
\label{eq:ellipticity}
    \epsilon = \sqrt{\frac{8 \pi}{15}}\frac{Q_{22}}{I_{zz}}~,
\end{equation}
where $I_{zz}$ is the principal moment of inertia.\\

In order to compute $Q_{22}$, we follow the general relativistic perturbation formalism of Gittins \& Andersson~\cite{Gittins_MNRAS_2021} and solve coupled Einstein-fluid-elastic equations. The metric, fluid, and elastic perturbation variables and the boundary conditions at fluid-elastic interfaces as well as stellar surface are identical to those of Ref.~\cite{Gittins_MNRAS_2021}, and are therefore not repeated here. Crustal failure is quantified through the von Mises strain $\Theta(r,\theta,\phi)$ [Eq.~(33) of Ref.~\cite{Gittins_MNRAS_2021}]. For convenience, we define a radial strain profile by maximizing $\Theta$ over angular coordinates $(\theta,\phi)$. Unless otherwise stated, we adopt a breaking strain $\Theta_{\rm break}=0.1$~\cite{Horowitz&Kadau_2009}. Since the perturbations remain in the linear regime, the resulting $Q_{22}$ scales linearly with $\Theta_{\rm break}$, which can be smaller in polycrystalline models~\cite{Baiko&Chugunov2018,Caplan_2026}.\\

In this force-based approach, the resulting $Q_{22}$ depends on the nature of the deforming force. We consider the same representative source forces as in Ref.~\cite{Gittins_MNRAS_2021}, namely (i) the solution of Laplace's equation (corresponding to tidal deformations), (ii) a thermal pressure perturbation, of the form
\begin{equation}
\delta p_{\rm th}=\frac{k_{\rm B}\mathcal{\varepsilon}}{m_{\rm u}}\delta T,
\qquad
\delta T(r)=\left(\frac{r}{R}\right)^2\delta T(R),
\end{equation}
where $k_{\rm B}$ is the Boltzmann constant, $m_{\rm u}$ is the atomic mass unit, $\mathcal{\varepsilon}$ is the energy density, and $R$ is the stellar radius; and (iii) the same thermal pressure perturbation, but restricted to the region outside the core. However, here we do not terminate the calculation when the top of the outer crust first reaches the breaking strain. Instead, we continue to increase the strength of the deforming force and allow regions with $\Theta>\Theta_{\rm break}$ to yield. 
Such regions are subsequently treated as fluid. This treatment of the broken crust regions as purely fluid can be seen as a simplification. In reality, these regions may break into smaller pieces and flow granularly or exhibit a plastic flow, as suggested by recent simulations~\cite{Caplan_2026}. The actual post-yield behavior of the large regions of the crust is difficult to anticipate and 
is left for future studies. Within our treatment, the fractured layers can give rise to multiple fluid-elastic interfaces within the crust. The locations of these interfaces are determined from the radial strain profile by identifying the points where the strain reaches the adopted breaking threshold. The perturbation equations are then solved again with the updated boundary locations. At each fluid-elastic interface, we impose the continuity of the metric perturbations, radial displacement, and the traction components, following the prescription discussed in Ref.~\cite{Gittins_MNRAS_2021}. Since the strain profile itself depends on the positions of these interfaces, some regions within the updated elastic regions may still exceed the breaking threshold after each iteration. We therefore repeat the procedure of identifying the yielded regions and updating the interface locations until convergence is achieved, which we define as a maximum change in the interface locations of less than $1$\,m between two successive iterations. This leads to a self-consistent fluid-elastic configuration for each forcing amplitude and the corresponding $Q_{22}$. \\

The shear modulus ($\mu$) of the NS crust is given by~\cite{Ogata_1990},
\begin{equation}
\label{eqn:shear_modulus}
\mu = 0.1194\left(\frac{4\pi}{3}\right)^{1/3}\left(\frac{n_b}{A_{\rm cell}}\right)^{4/3}(eZ)^2 \, .
\end{equation}
Here, $n_b$ is the baryon number density, $A_{\rm cell}$ is the mass number of the Wigner--Seitz cell, $Z$ is the number of protons bound within the nuclear cluster, and $e$ is the elementary electric charge. We express $\mu$ in $\mathrm{MeV\,fm^{-3}}$, $n_b$ in $\mathrm{fm^{-3}}$, and $e^2$ in $\mathrm{MeV\,fm}$. We further include the finite-size correction to the shear modulus, which reduces its value by a factor~\cite{Zemlyakov&Chugunov23_sph}
\begin{equation}
\label{eq:FS_corr}
    F = \biggl(1-\frac{u^{5/3}}{2-4u^{1/3}+3u}\biggr),
\end{equation}
where $u$ is the volume fraction occupied by clusters. Throughout this work, we neglect the possible presence of nuclear pasta phases in the deep inner crust. This will be investigated in a forthcoming publication~\cite{Maiti_pasta_in_prep}.
\\


In this work, we adopt the realistic EoS of BSk24 model~\cite{Pearson_MNRAS_2018,Shchechilin_2024}, which provides a unified and consistent quantum description of the crust and core of a neutron star. This EoS is found to be compatible with current astrophysical observations, including the tidal deformability constraint derived from the GW detection of the binary NS merger event GW170817~\cite{Perot+19}. 



\section{Results and Discussion}
\label{sec:results}

\begin{figure*}[htbp]
    \centering
    \includegraphics[width=1.0\linewidth]{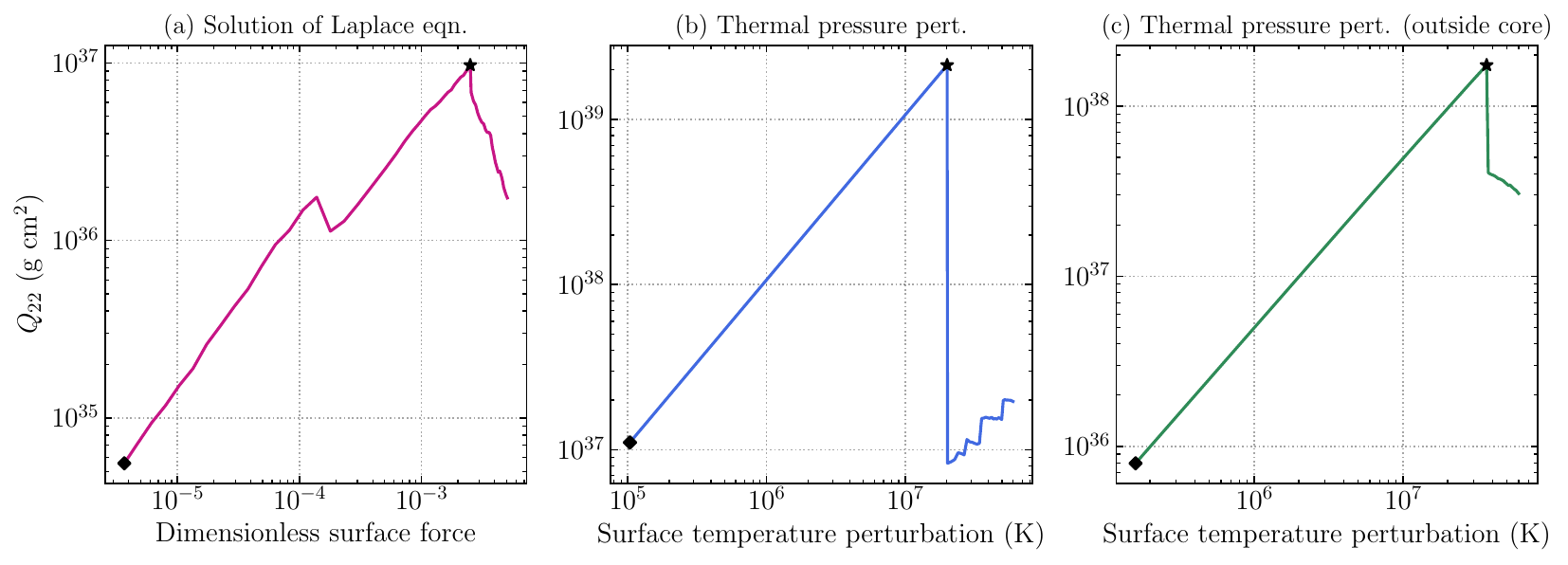}
    \caption{Quadrupolar deformation ($Q_{22}$) as a function of the perturbation strength at the stellar surface of a $1.4M_\odot$ neutron star for different plausible source forces
    discussed in the text.
The black diamond marks the onset of crustal failure, where the top of the outer crust first reaches the breaking strain. The black star denotes the maximum $Q_{22}$ that the crust can sustain.}
   \label{fig:Q22_vs_surf_force_1.4}
\end{figure*}

\begin{figure*}[htbp]
    \centering
    \includegraphics[width=1.0\linewidth]{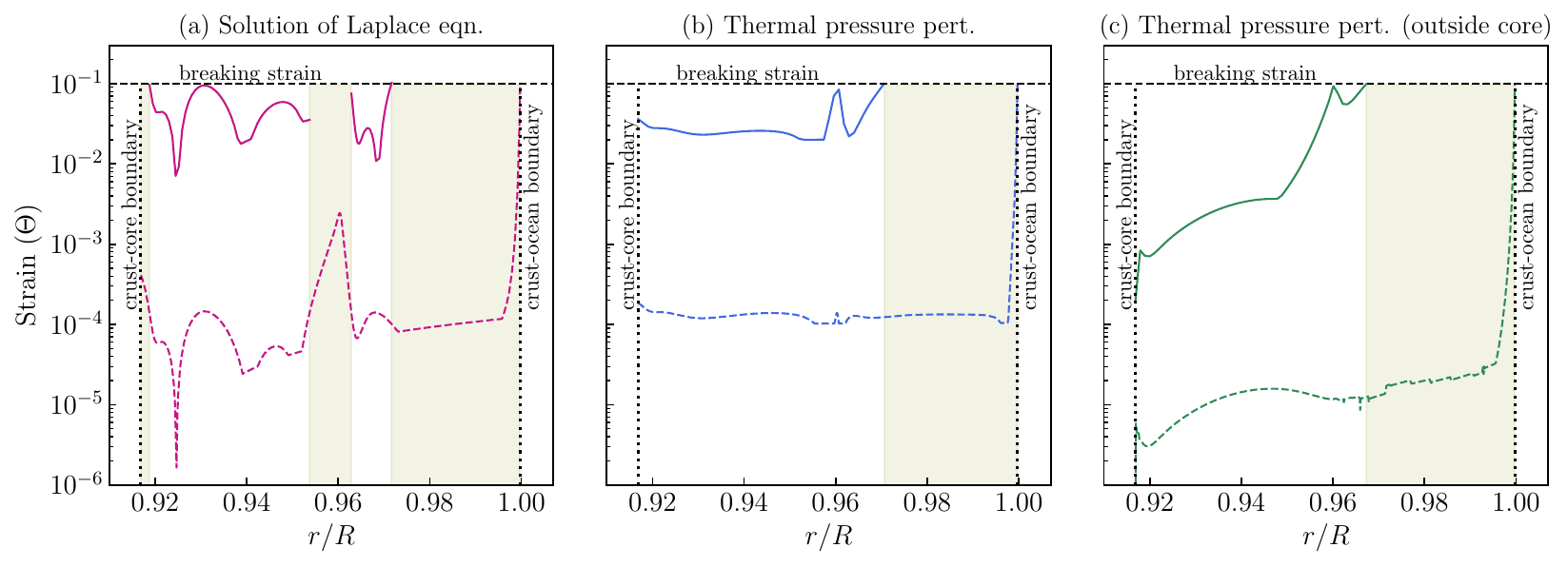}
    \caption{Radial strain profiles (maximized over angular coordinates $\theta$ and $\phi$) in the crust of a $1.4M_\odot$ NS 
    for different plausible source forces discussed in the text. The colored dashed and solid curves correspond to the onset of crustal failure and the configuration yielding the maximum sustainable quadrupolar deformation, respectively. Shaded regions (associated with solid curves only) indicate crustal layers where the strain exceeds the breaking threshold and are therefore treated as fluid.}

    \label{fig:strain_prof}
\end{figure*}

Fig.~\ref{fig:Q22_vs_surf_force_1.4} shows the $Q_{22}$ as a function of the perturbation strength at the stellar surface for a $1.4M_\odot$ NS in the presence of the representative deforming forces considered in this work. The black diamond marks the onset of crustal failure, where the top of the outer crust first reaches the breaking strain, while the black star denotes the maximum $Q_{22}$ sustainable by the crust. Initially, $Q_{22}$ increases linearly with the forcing amplitude. As the forcing is increased further, progressively larger regions of the crust exceed the breaking strain and are treated as fluid. Consequently, the effective thickness of the elastic crust decreases. At the same time, the remaining elastic regions sustain larger strains and are therefore able to support larger deformations. The maximum sustainable $Q_{22}$ is determined by the competition between these two effects.
Beyond a critical forcing amplitude, the reduction in the effective elastic crust width dominates, causing $Q_{22}$ to decrease despite the larger strain in the surviving elastic regions.\\

The detailed behavior can be understood from the radial strain profiles shown in Fig.~\ref{fig:strain_prof}. The vertical black dotted lines indicate the crust-core and crust-ocean boundaries for the BSk24 EoS, while the horizontal black dashed line marks the breaking-strain threshold. In each panel, the colored dashed and solid curves correspond to the onset of crustal failure and the configuration yielding the maximum sustainable $Q_{22}$, respectively. The shaded regions denote portions of the crust in the maximum $Q_{22}$ configuration, where the strain exceeds $\Theta_{\rm break}$ and are therefore treated as fluid. As seen in the figure, the strain profile depends on the unknown nature of the deforming force. For the Laplace-potential model,
 the peak in the strain profile near the outer-to-inner crust transition ($r/R\sim0.96$) reaches the breaking threshold before the global maximum $Q_{22}$ is attained. The resulting formation of additional fluid-elastic interfaces produces a sudden reduction in the effective elastic crust width and gives rise to the kink visible in the left panel of Fig.\ref{fig:Q22_vs_surf_force_1.4}. After this transition, $Q_{22}$ resumes its growth with increasing forcing amplitude until the global maximum is reached. In contrast, for the thermal-pressure perturbation models (see middle and right panels of Figs.~\ref{fig:Q22_vs_surf_force_1.4} and \ref{fig:strain_prof}), when the strain near the same location reaches the breaking threshold, the maximum sustainable $Q_{22}$ is achieved. Further increases in the forcing amplitude lead to a rapid reduction of the effective elastic crust volume and a corresponding sharp drop in $Q_{22}$. This decrease is more pronounced when the thermal perturbation acts throughout the star than when it is restricted to the region outside the core.\\

Our calculations therefore demonstrate the existence of a well-defined maximum sustainable $Q_{22}$. Relative to the standard approach of terminating the calculation at the onset of outer-crust failure~\cite{Gittins_MNRAS_2021}, the present treatment increases the maximum sustainable $Q_{22}$ by more than two orders of magnitude. However, the actual $Q_{22}$ realized in NS depends on the nature and strength of the underlying deforming mechanism and may not reach this theoretical value. \\

\begin{figure}[!h]
    \centering
    \includegraphics[width=1.0\linewidth]{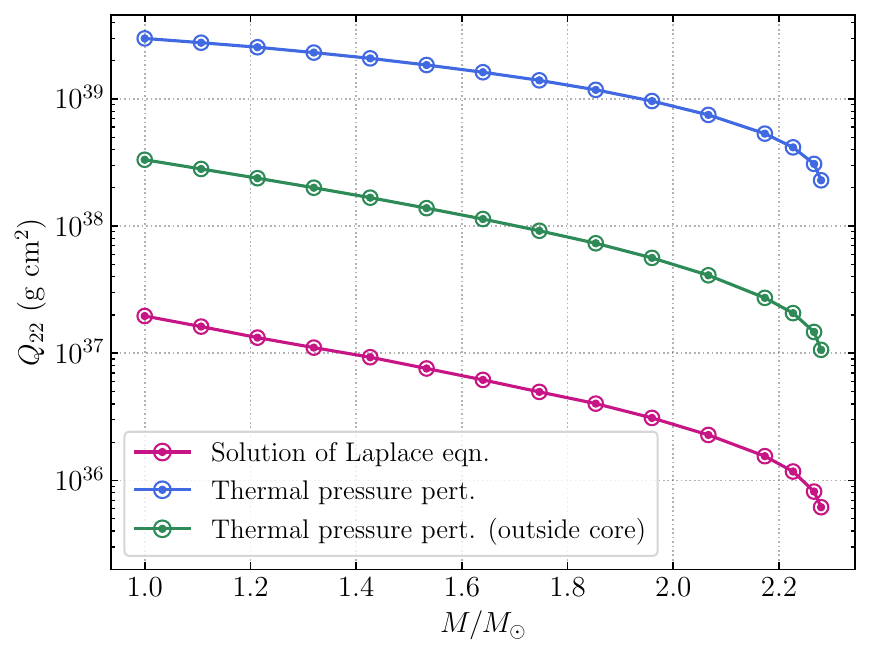}
    \caption{Maximum quadrupolar deformations ($Q_{22}$) sustainable by the crust along neutron star mass sequences for the source forces considered in this work.}
    \label{fig:Q22_mass_seq}
\end{figure}

In Fig.~\ref{fig:Q22_mass_seq}, we display the maximum sustainable $Q_{22}$ as a function of NS mass for the three deforming-force models considered in this work. In all cases, the maximum sustainable $Q_{22}$ decreases monotonically with increasing stellar mass. This behavior is expected because more massive NSs possess thinner crusts and therefore a smaller elastic volume available to support non-axisymmetric deformations. The ordering of the obtained maximum $Q_{22}$ among the three models remains unchanged throughout the mass range considered: the largest quadrupoles are obtained for thermal-pressure perturbations acting throughout the star, followed by thermal perturbations restricted to the region outside the core, while the Laplace-potential model yields the smallest deformations. This hierarchy is consistent with the results of Ref.~\cite{Gittins_MNRAS_2021}. However, the absolute values of the maximum sustainable $Q_{22}$ are enhanced by more than two orders of magnitude across the entire mass range in the present treatment. Note that, as discussed in Refs.~\cite{Gittins_MNRAS_2021, Maiti_pasta_in_prep}, the $Q_{22}$ evaluated at the onset of crustal failure is highly sensitive to the unknown crust-ocean transition density ($n_{\mathrm{co}}$). In contrast, the maximum $Q_{22}$ obtained with the present treatment does not depend on $n_{\mathrm{co}}$, because progressive crustal yielding shifts the effective fluid-elastic interface deeper into the crust, making the original crust-ocean boundary irrelevant for the final maximum deformation. \\

\begin{figure}[!h]
    \centering
    \includegraphics[width=1.0\linewidth]{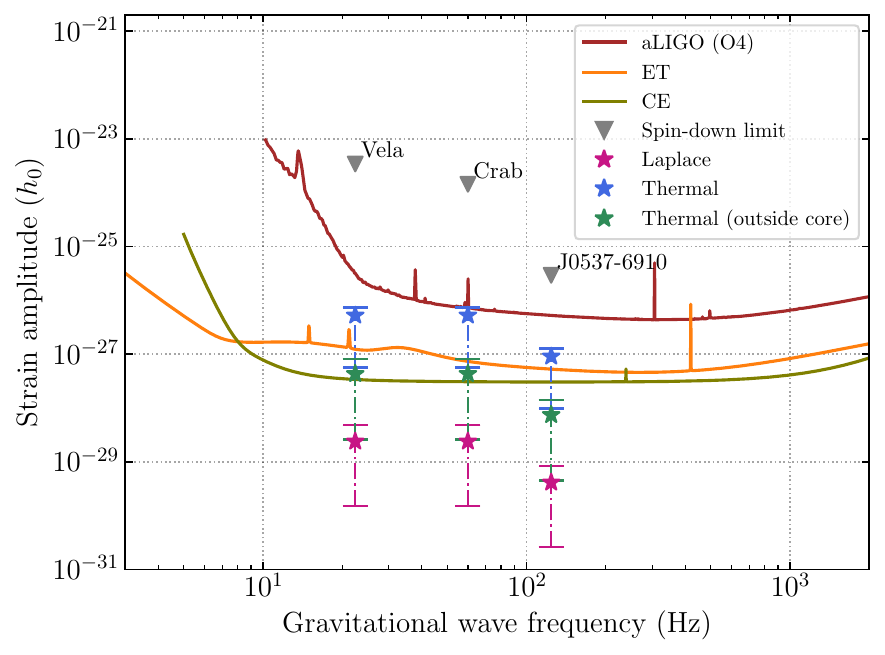}
    \caption{Maximum GW strain amplitudes depending on the nature of the source of perturbation as a function of GW frequency for selected targeted pulsars. The detector noise power spectral densities are obtained from~\cite{LIGO_noise_curves}. See text for more details.}
    
    \label{fig:strain_amplitude_GW}
\end{figure}

To assess the detectability of the resulting mountains, we estimate the maximum CW strain amplitude for three promising 
pulsars in recent LVK CW searches~\cite{Abac_LVK2025_O4a} during the first part of the fourth observing run (O4a): Vela, Crab, and PSR J0537$-$6910.
The maximum strain amplitude is computed from the maximum sustainable $Q_{22}$ using
\begin{equation}
h_0=\frac{16\pi^2G}{c^4}\frac{I_{zz}\epsilon f_{\rm rot}^2}{d},
\end{equation}
where $G$ and $c$ are the gravitational constant and the speed of light, respectively, $f_{\rm rot}$ is the pulsar spin frequency, and $d$ is the source distance. The pulsar properties are taken from Ref.~\cite{Abac_LVK2025_O4a}, while the ellipticity is obtained from Eq.~\ref{eq:ellipticity}.\\

The maximum strain amplitudes are shown in Fig.~\ref{fig:strain_amplitude_GW}, together with the spin-down limits and the sensitivity curves of Advanced LIGO (aLIGO) 
, Einstein Telescope (ET), and Cosmic Explorer (CE). Since the masses of the above-mentioned isolated pulsars are not directly measured, the colored stars in Fig.~\ref{fig:strain_amplitude_GW} denote the maximum strain amplitudes assuming a canonical mass value of $1.4M_\odot$. The vertical bars indicate the variation in the maximum strain amplitude obtained by varying the stellar mass over the range $1M_\odot \le M \le M_{\mathrm{max}}$, where $M_{\mathrm{max}} = 2.28M_\odot$ is the maximum mass supported by the BSk24 EoS. The detector sensitivity is estimated as~\cite{Jaranowski_1998, Abbott_LVK2004PRD}
\begin{equation}
h_0^{\rm sens}\approx 11.4\sqrt{\frac{S_n(f)}{T_{\rm obs}}}\;,
\end{equation}
where $S_n(f)$ is the detector noise power spectral density and $T_{\rm obs}=2$ yr is the assumed observation time. The factor 11.4 corresponds to the signal-to-noise ratio threshold for a fully coherent search. \\

In Fig.~\ref{fig:strain_amplitude_GW}, the maximum strain amplitudes obtained in our proposed treatment remain below the sensitivity of the current detector (aLIGO). However, for the thermal-pressure perturbation scenarios, the CW signals from the considered pulsars may be detectable by next-generation observatories such as ET and CE. In contrast, the maximum strains obtained using the Laplace-potential model remain below the projected sensitivities of these detectors. Future CW detections
may therefore provide valuable constraints on the mechanisms responsible for the formation of NS mountains.

\section{Conclusions}
\label{sec:conclusions}

Even though numerous compact-binary coalescence events have been detected, CW from rotating NSs remains elusive. This motivates continued refinement of both search strategies and theoretical models.\\

In this work, we revisited the formation of NS mountains within a fully general relativistic framework by introducing 
a self-consistent treatment of crustal yielding. By following the progressive evolution of yielded regions as the deforming force increases, we determine the maximum quadrupole deformation that can be supported beyond the onset of crustal failure. Our approach yields the maximum sustainable quadrupole moments, and hence ellipticities, that exceed previous estimates by more than two orders of magnitude. In this work, we assume that fractured regions no longer sustain elastic stresses; however, if they are, then the crust
could support even larger quadrupolar deformations. These results demonstrate that accounting for the progressive yielding of the crust can substantially modify the maximum CW signal strain amplitude, improving the prospects for detection with next-generation detectors. Future detections could also reveal valuable insights into the physical mechanisms responsible for mountain formation as well as the internal structure of NSs, establishing CW astronomy as a unique probe of dense matter.


\section{Acknowledgements}

The authors thank Dr. Fabian Gittins for providing data and clarifications that aided the validation of our numerical scheme. R.M. acknowledges the use of the IUCAA HPC
cluster Pegasus for computational work. 
The work of N.S. was financially supported by the FWO (Belgium) and the Fonds de la Recherche Scientifique (Belgium) under the Excellence of Science (EOS) programme (project No. 40007501) and JSPS KAKENHI Grant No. JP25H01269.

\bibliography{reference}
\end{document}